\documentclass[acmsmall]{acmart}
\usepackage[T1]{fontenc}
\usepackage{adjustbox}
\usepackage{threeparttable}
\usepackage{multirow}
\usepackage{tabularx}
\usepackage{enumitem}
\usepackage{pifont}
\usepackage{caption}
\usepackage{graphicx}
\usepackage{float} 
\usepackage{subcaption}
\usepackage{makecell}
\usepackage{soul}
\usepackage{tcolorbox}
\usepackage{mdframed}
\tcbuselibrary{skins}
\tcbuselibrary{breakable}

\usepackage{caption}
\usepackage{graphicx}
\usepackage{float} 
\usepackage{subcaption}
\usepackage{soul}
\usepackage{mdframed}
\usepackage{makecell} 
\usepackage[normalem]{ulem} 
\usepackage[table]{xcolor}

\newcommand{\tech}{\textsc{RAVEN}}

\AtBeginDocument{%
  }

\setcopyright{acmlicensed}
\copyrightyear{2025}
\acmYear{2025}
\acmDOI{XXXXXXX.XXXXXXX}
\acmConference[Conference acronym 'XX]{Make sure to enter the correct
  conference title from your rights confirmation email}{June 03--05,
  2018}{Woodstock, NY}
\acmISBN{978-1-4503-XXXX-X/2018/06}

\newcommand{\finding}[1]{%
    \begin{tcolorbox}[
        enhanced,
        colback=gray!10,
        colframe=gray!65,
        boxrule=0pt,
        leftrule=2pt,
        arc=4pt,
        left=3pt,
        right=3pt,
        top=5pt,
        bottom=4pt]
        #1
    \end{tcolorbox}%
}

\newcommand{\knowledgefield}[2]{%
    \noindent
    \begin{tabularx}{\linewidth}{
        @{}>{\bfseries\raggedright\arraybackslash}
        p{0.26\linewidth} X@{}
    }
        #1 & #2 \\
    \end{tabularx}
    \par\vspace{0pt}
}
\tcbuselibrary{breakable}

\newtcolorbox{knowledgebox}[3]{
    breakable,
    title={#1 \hfill #2},
    colback=#3!5!white,
    colbacktitle=#3!20!gray!10,
    coltitle=black,
    colframe=#3!40,
    fonttitle=\bfseries\large,
    boxrule=0pt,
    arc=4pt,
    left=5pt,
    right=5pt,
    top=5pt,
    bottom=5pt,
    toptitle=5pt,
    bottomtitle=5pt
}

\begin{document}

\title{RAVEN: Repository-Aware Code \underline{R}eview via Context N\underline{av}igation and R\underline{e}usable Review K\underline{n}owledge}

\author{Shuochuan Li}
\email{lishuochuan@tju.edu.cn}
\affiliation{%
  \institution{Tianjin University}
  \city{Tianjin}
  \country{China}
}

\author{Dong Wang}
\authornote{Corresponding Author.}
\affiliation{%
  \institution{Tianjin University}
  \city{Tianjin}
  \country{China}
}

\author{Patanamon Thongtanunam}
\affiliation{%
  \institution{The University of Melbourne}
  \city{Victoria}
  \country{Australia}
}

\author{Zan Wang}

\email{wangzan@tju.edu.cn}
\affiliation{%
  \institution{Tianjin University}
  \city{Tianjin}
  \country{China}
}

\author{Wentao Zou}
\affiliation{%
  \institution{Huawei Technologies Co., Ltd.}
  \city{Shenzhen}
  \country{China}
}

\author{Pengnian Qi}
\affiliation{%
  \institution{Huawei Technologies Co., Ltd.}
  \city{Shenzhen}
  \country{China}
}

\author{Guangtai Liang}
\affiliation{%
  \institution{Huawei Technologies Co., Ltd.}
  \city{Shenzhen}
  \country{China}
}

\author{Junjie Chen}
\affiliation{%
  \institution{Tianjin University}
  \city{Tianjin}
  \country{China}
}

\renewcommand{\shortauthors}{Li et al.}

\begin{abstract}
Code review is a crucial practice for ensuring software quality, motivating extensive research on automated code review.
Recent advances in code agents have further extended automated code review from analyzing isolated code changes to actively exploring repository-level context.
However, existing agentic approaches rely on incremental, tool-based exploration and mainly use model parametric knowledge or predefined review rules.
Such exploration driven by locally observed evidence may overlook cross-file evidence required for reliable review, while review knowledge in historical reviews (e.g., repository-specific practices and review patterns) remains underutilized.
To address these limitations, we propose \tech{}, a repository-aware and review-knowledge-augmented agentic framework for review comment generation.
Specifically, \tech{} first constructs a task-oriented repository navigation to guide subsequent agent exploration.
It then transforms historical reviews into reusable review knowledge, enabling agents to leverage repository-specific practices and review patterns.
Finally, \tech{} leverages a review harness to integrate repository navigation and review knowledge for evidence-grounded review comment generation.
We conduct extensive experiments across three contemporary LLMs, showing that \tech{} consistently outperforms strong baselines in both review issue identification and localization, with average F1 improvements of 44.2\% and 39.3\%, respectively.
Human evaluation further confirms substantially higher comment usefulness, highlighting the value of combining repository navigation with reusable review knowledge for more reliable agentic code review.
\end{abstract}




\maketitle

\section{Introduction}

Code review is a fundamental software quality assurance practice that identifies defects, inappropriate design decisions, and potential bugs before code changes are integrated into software systems~\cite{bacchelli2013expectations,wang2021can,wang2021understanding}.
Despite its benefits in early issue detection, knowledge sharing, and coding standard enforcement, manual code review remains labor- and knowledge-intensive, as reviewers must understand not only the changed code but also surrounding implementations, project conventions, and design intent~\cite{macleod2017code}.
Consequently, automated code review has attracted increasing attention for improving review efficiency and consistency~\cite{DBLP:journals/tse/TufanoDMCB24}.
A central task in this domain is \textbf{review comment generation}, which aims to identify potential issues in code changes and provide actionable suggestions for subsequent refinement.

Recent years have witnessed substantial progress in automated review comment generation, spanning information retrieval-, pretrained language model-, LLM-, and agent-based approaches.
Early methods retrieve comments from similar historical changes~\cite{DBLP:conf/sigsoft/HongTTA22} or learn review-specific representations from large-scale datasets~\cite{DBLP:conf/sigsoft/LiLGDJJMGSFS22}.
Recently, LLM-based approaches adapt general-purpose LLMs through parameter-efficient fine-tuning~\cite{DBLP:conf/issre/LuYLYZ23} and incorporate task- or organization-specific knowledge to improve review generation~\cite{DBLP:journals/tse/NashaatM24,DBLP:journals/tosem/YuRSZSWWXW25}.
Beyond single-model approaches, agent-based methods extend automated review through collaborative and specialized workflows.
For instance, CodeAgent~\cite{DBLP:conf/emnlp/TangKSLLETKB24} and Hydra-Reviewer~\cite{ren2025hydrareviewer} adopt multi-agent review, RevAgent~\cite{li2026revagent} employs issue-specialized agents, and AgenticSCR~\cite{charoenwet2026agenticscrautonomousagenticsecure} extends agentic review to security vulnerability detection, demonstrating the growing capability of agents for automated code review.

However, most existing approaches~\cite{DBLP:conf/sigsoft/HongTTA22,DBLP:conf/sigsoft/LiLGDJJMGSFS22,DBLP:conf/issre/LuYLYZ23,DBLP:journals/tosem/YuRSZSWWXW25,li2026revagent} primarily formulate review generation around localized code changes (e.g., changed methods or diff hunks), and may overlook cross-file dependencies (e.g., function definitions, callers, and inheritance relations) required to assess if a suspected issue is triggered, propagated, or mitigated elsewhere in the repository.
Zhang et al.~\cite{zhang2026aacrbench} further show that many real-world review issues require repository-level information and that performance is sensitive to context selection and granularity.
Context-aware approaches~\cite{zhang2025laura,ren2025hydrareviewer} mitigate this limitation by augmenting code changes with additional context (e.g., enclosing code or entire files), but their context is still determined by predefined extraction strategies rather than adapted to individual review tasks.
Code agents~\cite{li2026opencodereview,openai2026codexreview,anthropic2026claudecode,charoenwet2026agenticscrautonomousagenticsecure} provide a more flexible alternative through dynamic repository exploration.
However, their incremental exploration is driven by previously observed evidence, making subsequent navigation sensitive to early local observations and potentially causing redundant searches or missed dependencies.
Hence, the key challenge is not simply providing more repository context, but effectively guiding agents toward repository evidence relevant to the current review task.
This leads to our first challenge: \textbf{How can we effectively guide agent exploration towards information relevant to the review task?}

Beyond context acquisition, effective code review also requires understanding \textit{how the gathered evidence should be interpreted}.
Repository code alone does not explicitly reveal project-specific criteria for assessing local conventions, architectural decisions, or business constraints.
OpenCodeReview~\cite{li2026opencodereview} partially addresses this issue through explicit textual review rules organized by programming language and file type. However, these rules are predefined and generic, limiting their ability to capture repository-specific and evolving review practices.
Historical reviews provide a richer source of such knowledge by recording recurring risks, project expectations, and developers' judgments, yet this experience remains largely underutilized in automated code review.
Prior studies~\cite{zhu2025vulinstruct,wang2026effiskill} suggest that historical software-engineering experience can be distilled into reusable knowledge to guide reasoning on unseen tasks.
This leads to our second challenge: \textbf{How can we distill historical code reviews into reusable review knowledge and effectively leverage it to guide review comment generation?}

To address these challenges, we propose \tech{}, a repository-aware and review-knowledge-augmented agentic framework for review comment generation.
In particular, \tech{} coordinates repository navigation, review knowledge operationalization, and knowledge-guided review through three complementary mechanisms.
First, Task-oriented Repository Navigation provides code agents with a constructed, focused repository view for the target code change before repository exploration.
It decomposes change-induced information needs and discovers relevant repository contexts with their dependencies to guide subsequent inspection.
Second, Review Knowledge Operationalization transforms historical reviews from target and external repositories into reusable review knowledge and executable review procedures, capturing repository-specific practices and transferable issue patterns.
Third, Knowledge-guided Review Harness coordinates repository navigation and operationalized review knowledge to identify potential issues, verify them, and generate final review comments.
Through this process, repository navigation guides agents on \textit{where to inspect} potential issues, review knowledge specifies \textit{what and how to inspect} them, and the review harness coordinates both to ground final review decisions in current repository evidence.

To evaluate \tech{}, we use AACR-Bench~\cite{zhang2026aacrbench} and ContextCRBench~\cite{hu2026contextcrbench} for knowledge operationalization and evaluation.
We compare \tech{} with two state-of-the-art agentic review approaches, AACR~\cite{zhang2026aacrbench} and OpenCodeReview~\cite{li2026opencodereview}, as well as the Codex Review tool~\cite{openai2026codexreview}, across three contemporary LLMs (i.e., DeepSeek-V4-Flash, GPT-5.6-Terra, and Claude-Sonnet-5).
\tech{} consistently achieves average improvements of 44.2\% and 39.3\% over the strongest baselines in semantic- and line-level F1, respectively.
Human evaluation further shows that the proportion of review outputs judged useful is 13.06 percentage points higher than the strongest baseline.
We further assess the fidelity of the constructed review knowledge, finding that 79.95\% of sampled abstraction chains remain faithful end-to-end, with higher fidelity at later abstraction stages.
Overall, these results demonstrate the effectiveness of jointly leveraging task-oriented repository navigation and reusable historical review knowledge for repository-level automated code review.

\smallskip
\noindent
\textbf{Contributions.}
Our contributions are four-fold: 
\begin{enumerate}[label=(\Roman*), align=left]
    \item We propose \tech{}, a repository‑aware, review‑knowledge‑augmented framework for review comment generation, enabling code agents to reason beyond localized changes while grounding review decisions in repository evidence.
    \item We introduce three novel mechanisms: \textit{Task‑oriented Repository Navigation} to guide where to inspect, \textit{Review Knowledge Operationalization} to distill historical reviews into reusable knowledge and executable procedures, and a \textit{Knowledge‑guided Review Harness} to verify candidate issues against repository evidence before review comment generation.
    \item We conduct comprehensive automatic and human evaluations showing that \tech{} consistently improves repository-level review comment generation across diverse model backbones and issue categories, while also producing practically useful review comments.
    \item To support future research, we publicly release our replication package~\cite{our/url}, which includes all necessary code and resources to reproduce the results.
\end{enumerate}

\smallskip
\noindent
\textbf{Paper Organization.}
The remainder of this paper is organized as follows.
Section~\ref{sec:related_work} positions our work in relation to prior research.
Section~\ref{sec:approach} presents the design of \tech{}.
Section~\ref{sec:experimental_setup} describes the experimental setup.
Section~\ref{sec:results} presents the experimental results and answers the research questions.
Section~\ref{sec:discussion} provides further analysis and discussion of our findings.
Section~\ref{sec:threat} discusses threats to validity.
Finally, we conclude the paper and highlight directions for future work in Section~\ref{sec:conclusion}.

\section{Related Work}
\label{sec:related_work}

\textbf{Automated Code Review.}
Modern code review is a collaborative quality-assurance practice where developers inspect code changes, identify issues, and refine changes before integration~\cite{bacchelli2013expectations,rigby2013convergent}. 
Early retrieval- and pretrained-model-based approaches~\cite{DBLP:conf/sigsoft/HongTTA22,DBLP:conf/icse/TufanoPTPB21,DBLP:conf/icse/TufanoMMPPB22,DBLP:conf/sigsoft/LiLGDJJMGSFS22,DBLP:conf/sigsoft/LiYJYLHLZ22} learn or retrieve review comments from code changes but provide limited reasoning over complex review scenarios.

With the emergence of LLMs, recent studies have explored more powerful code understanding and flexible review generation. 
Early approaches adapt LLMs for code review through fine-tuning or specialized generation strategies, such as LLaMA-Reviewer~\cite{DBLP:conf/issre/LuYLYZ23}, CarLLM~\cite{DBLP:journals/tosem/YuRSZSWWXW25}, and CodeDoctor~\cite{DBLP:journals/ase/LiWWHWLH25}. 
Other methods improve review quality by incorporating additional signals, including rule-based filtering~\cite{DBLP:journals/corr/abs-2501-15134} or predefined contextual information~\cite{zhang2025laura}. 
However, these approaches mainly rely on local or statically constructed context and cannot actively explore repositories during review.
Recent studies further introduce multi-agent collaboration for code review. 
CodeAgent~\cite{DBLP:conf/emnlp/TangKSLLETKB24}, Hydra-Reviewer~\cite{ren2025hydrareviewer}, and RevAgent~\cite{li2026revagent} improve review generation through role decomposition and agent collaboration, but remain limited by predefined specialization rather than autonomous repository exploration.
More recently, agentic review systems enable active repository inspection during inference. 
For example, OpenCodeReview~\cite{li2026opencodereview} combines tool-based exploration with specialized reviewers, predefined review rules, and independent reflection, while SWE-Review~\cite{wang2026swereview} introduces a reviewer agent into an iterative generate--review--revise workflow.

However, existing approaches either rely on predefined/local context or underutilize repository-specific review experience.
To address these limitations, \tech{} provides task-oriented repository navigation before exploration and abstracts historical reviews into reusable and executable knowledge to guide repository inspection and generate evidence-grounded review comments.


\smallskip
\noindent
\textbf{Code Review Benchmarks.}
Early code review datasets mainly consist of historical code changes paired with reviewer comments or subsequent revisions, and therefore primarily support fragment-level review generation~\cite{DBLP:conf/icse/TufanoPTPB21,DBLP:conf/sigsoft/LiLGDJJMGSFS22}.
Recent benchmarks increasingly incorporate richer contextual and repository-level information, but emphasize different evaluation settings.
ContextCRBench~\cite{hu2026contextcrbench} enriches historical reviews with issue, pull-request (PR), and enclosing-code context, while CodeFuse-CR-Bench~\cite{guo2025codefusecrbench} and SWR-Bench~\cite{zeng2026swrbench} provide repository-level review instances.
AACR-Bench~\cite{zhang2026aacrbench} focuses on agentic code review with complete repository access and fine-grained review annotations.
Other benchmarks, including c-CRAB~\cite{zhang2026ccrab}, CR-Bench~\cite{pereira2026crbench}, and SWE-Review-Bench~\cite{wang2026swereview}, investigate complementary aspects of repository-interacting review agents, including review utility, false positives, and downstream revisions.


In our study, we adopt AACR-Bench, whose annotations are cross-validated by more than 80 senior software engineers, and its fine-grained positive and negative annotations directly support the evaluation of issue identification and false-positive behavior in code review, making it a reliable benchmark for our setting.
ContextCRBench is additionally used as a large-scale source of historical reviews for cross-repository knowledge construction.
Details are described in Section~\ref{sec:experimental_dataset}.

\section{Approach}
\label{sec:approach}

\begin{figure*}[t]
  \centering
  \includegraphics[width=0.95\linewidth]{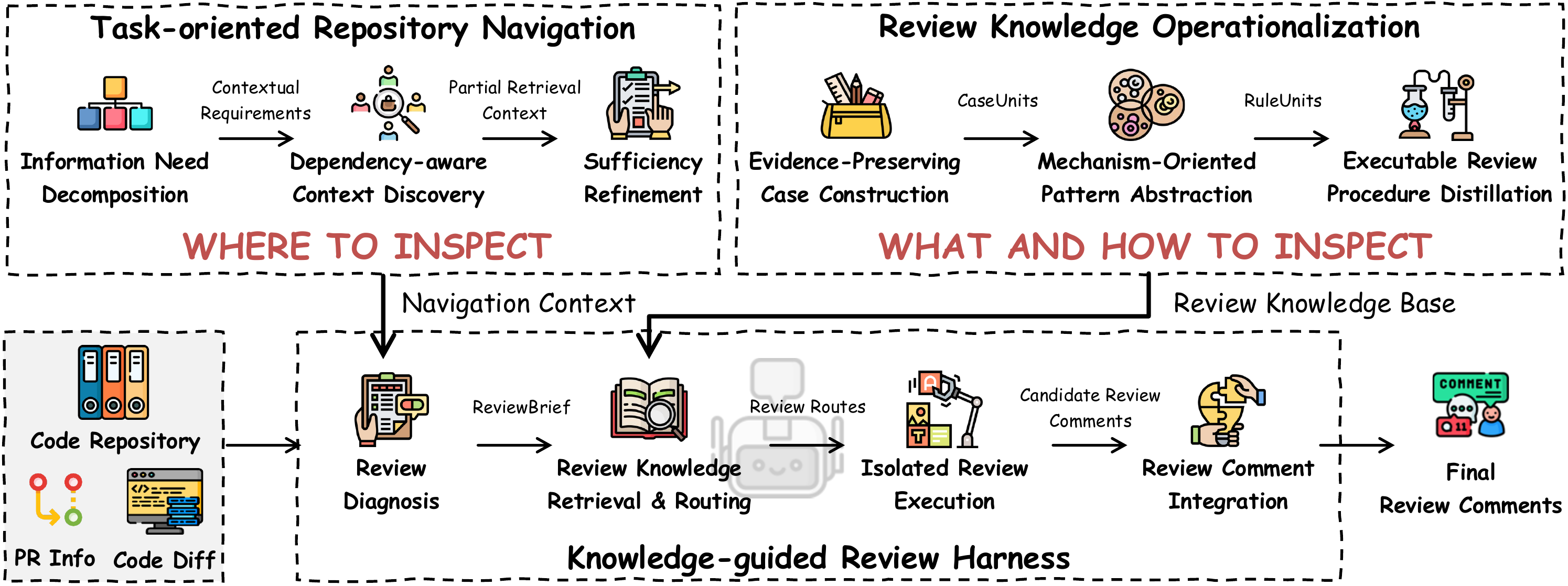}
  \caption{The overview of \tech{}} 
  \label{fig:overview}
  \vspace{-1em}
\end{figure*}

This section introduces \tech{}, a repository-aware code review framework with three complementary mechanisms, as illustrated in Figure~\ref{fig:overview}.
Given a PR, including the code diff and PR information, Task-oriented Repository Navigation constructs a task-oriented repository view by retrieving relevant dependencies before agent exploration.
Review Knowledge Operationalization distills historical reviews into reusable knowledge and executable procedures.
Finally, Knowledge-guided Review Harness integrates the navigation context and review knowledge through four stages: diagnosis, knowledge retrieval and routing, isolated review, and comment integration.

\subsection{Task-oriented Repository Navigation}
\label{sec:minimal_context}

Existing review approaches~\cite{DBLP:conf/sigsoft/HongTTA22,DBLP:conf/sigsoft/LiLGDJJMGSFS22,DBLP:conf/issre/LuYLYZ23,DBLP:journals/tosem/YuRSZSWWXW25,li2026revagent} typically operate on code changes, while code agents can additionally explore repository-level information during review.
However, such exploration proceeds incrementally, with each action guided by previously observed context, making subsequent navigation sensitive to early exploration decisions.
An incomplete or biased initial context may therefore lead to redundant exploration or overlooked cross-file dependencies.
To mitigate this problem, \tech{} introduces \textit{Task-oriented Repository Navigation}, which provides the reviewing agent with compact repository guidance to steer subsequent exploration.
Rather than using simple agent tools (e.g., file search and symbol lookup) to retrieve repository information incrementally, the mechanism identifies the information required by the current review task, discovers relevant entities and dependencies, and iteratively refines them into sufficient navigation guidance.
As illustrated in Figure~\ref{fig:minimal_context}, the process consists of three stages as follows:

\textbf{Information Need Decomposition.}
Repository-level review requires heterogeneous information needs.
Some needs are explicitly tied to program entities and structural relations (e.g., locating method definitions or callers), while others concern behavioral or design semantics without concrete entity references (e.g., identifying configurations controlling retry behaviors).
Therefore, a single retrieval strategy cannot effectively capture both types of information~\cite{DBLP:journals/information/YaniK21,DBLP:journals/air/PengXNO23,DBLP:conf/naacl/AgrawalKA024}.
To address this, \tech{} adopts a hybrid query generation strategy combining structural and semantic retrieval, where structural retrieval establishes dependency-aware search boundaries and semantic retrieval identifies relevant entities within these boundaries.
Given PR information, code change, and repository knowledge-graph schema, an Analysis Agent decomposes the review target into information needs.
For each information need $q_i$, the agent generates a pair of complementary queries:
\begin{equation}
Q_i = \langle q_i^{g}, q_i^{s} \rangle ,
\label{eq:hybrid_query}
\end{equation}
where $q_i^{g}$ is a Cypher query specifying structural constraints over repository entities and relations, while $q_i^{s}$ is a natural-language (NL) query describing the corresponding behavioral or semantic requirement.
{For example, when reviewing a changed retry method, $q_i^{g}$ may retrieve its callers through a Cypher relation query, while $q_i^{s}$ may ask ``Which configuration determines the retry limit for this execution path''.
The former provides explicit structural anchors, whereas the latter captures semantically relevant context that may not be directly connected to the changed entity.

\begin{figure*}[t]
  \centering
  \includegraphics[width=0.95\linewidth]{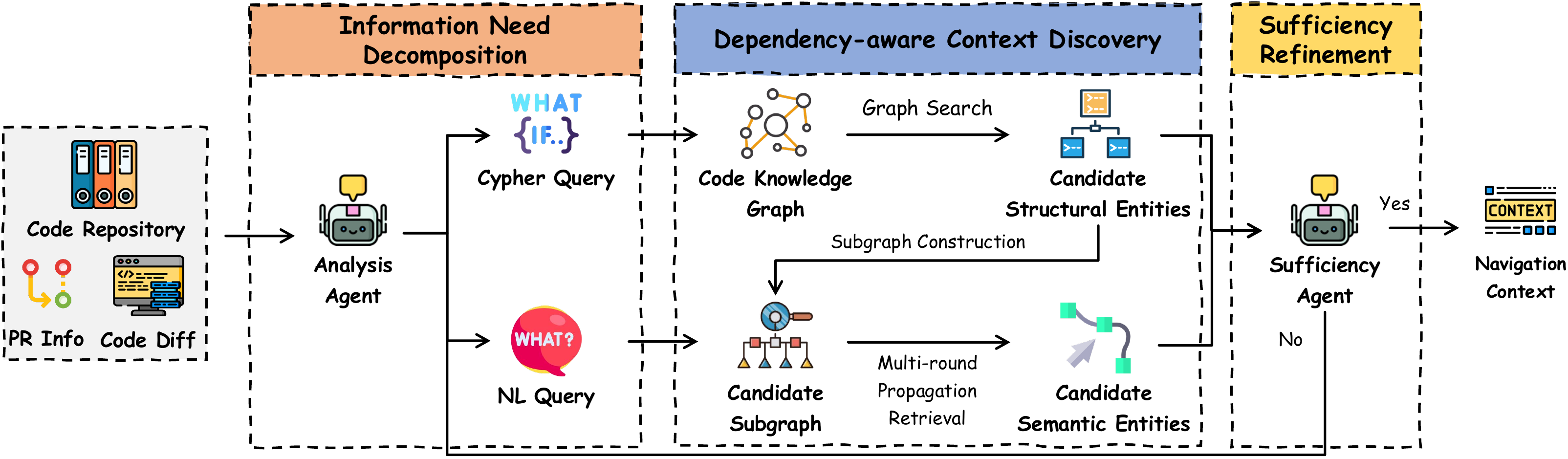}
  \caption{The Design of Task-oriented Repository Navigation} 
  \label{fig:minimal_context}
\end{figure*}

\textbf{Dependency-Aware Context Discovery.}
Given an information need $q_i$, \tech{} discovers review-relevant contexts by jointly leveraging structural dependencies and semantic relevance:
\begin{itemize}[leftmargin=10pt]
    \item \textit{Structural Context Discovery.}
Because review evidence is often distributed across dependency-connected entities rather than isolated files or methods, \tech{} models repository structure as a code knowledge graph, where program entities (e.g., files, classes, and methods) are represented as nodes and their structural/dependency relations are represented as edges.
We instantiate this using GitNexus~\cite{gitnexus}, which provides repository graph schemas and Cypher query interfaces.
Given each structural query $q_i^{g}$ generated in the preceding step, \tech{} executes $q_i^{g}$ over $\mathcal{G}$ to retrieve candidate structural entities $V_i^{g}$ satisfying the required structural constraints.
If $V_i^{g}$ is empty, \tech{} skips the corresponding semantic retrieval and proceeds with the remaining query pairs.
Unresolved information needs are revisited during subsequent retrieval iterations through query reformulation.
    \item \textit{Dependency-Aware Semantic Context Discovery.}
    Structural retrieval identifies entities satisfying explicit query constraints but may overlook semantically relevant entities in their surrounding dependencies.
Meanwhile, semantic retrieval over the entire repository may introduce substantial noise due to the large search space.
To balance relevance and coverage, \tech{} conducts semantic retrieval within a dependency-aware candidate space.
Specifically, since review-relevant evidence may reside in nearby dependencies, \tech{} uses the retrieved structural entities $V_i^{g}$ as anchors and performs bounded two-hop dependency traversal around each anchor to construct compact candidate subgraphs.
This bounded traversal limits redundant context that may interfere with agent reasoning, while more distant dependencies can be explored through reformulated queries in subsequent retrieval iterations.
The expanded subgraphs are unified into a candidate subgraph $G_i$ through a virtual root node that connects their top-level entities (e.g., modules or classes).
These virtual connections facilitate relevance propagation across otherwise disconnected subgraphs without representing actual program dependencies.
Within $G_i$, \tech{} ranks entities by jointly considering semantic relevance and structural dependencies.
Each repository entity $v$ is assigned an initial relevance score $s_{\mathrm{init},v}$ based on its semantic similarity to the NL query $q_i^{s}$, with $S_v^{(0)}=s_{\mathrm{init},v}$.
Subsequently, \tech{} adopts fixed-round propagation to incorporate dependency information into semantic ranking while avoiding expensive graph search strategies such as MCTS~\cite{shah2025ranger}.
The relevance score of node $v$ at propagation round $(t+1)$ is calculated as:
\begin{equation}
\small
\begin{aligned}
S_v^{(t+1)}
={}&
\alpha s_{\mathrm{init},v}
+
\beta
\frac{1}{\max(1,|N_{\mathrm{in}}(v)|)}
\sum_{u\in N_{\mathrm{in}}(v)}
S_u^{(t)}
+
\gamma
\frac{1}{\max(1,|N_{\mathrm{out}}(v)|)}
\sum_{u\in N_{\mathrm{out}}(v)}
S_u^{(t)},
\end{aligned}
\label{eq:semantic_propagation}
\end{equation}
where $N_{\mathrm{in}}(v)$ and $N_{\mathrm{out}}(v)$ denote upstream and downstream neighbors of $v$, respectively.
The coefficients $\alpha$, $\beta$, and $\gamma$, with $\alpha+\beta+\gamma=1$, balance semantic relevance and structural dependencies.
Following personalized propagation~\cite{Klicpera_2019}, we set $\alpha=0.6$ and $\beta=\gamma=0.2$, prioritizing query relevance while incorporating bidirectional dependency information.
Following bounded repository-graph retrieval~\cite{Ouyang_2025}, \tech{} performs two propagation rounds to balance dependency coverage and retrieval efficiency.
After propagation, entities are ranked by their scores, and Top-$K$ entities are retained as candidate semantic entities $V_i^{s}$.
This process allows entities with moderate semantic similarity to receive higher rankings through their connections to highly relevant entities, potentially improving the coverage of review-relevant dependencies.
\end{itemize}

\textbf{Context Sufficiency Refinement.}
The candidate entities retrieved from complementary signals provide useful repository context, but directly exposing raw graph structures and source code may introduce redundancy and obscure the key navigation signals.
\tech{} therefore compacts each selected entity into a navigation-oriented description containing its name, type, file path, and key structural or dependency relations (e.g., callers, callees, and containing entities).
These descriptions form a compact repository navigation map, while detailed code is accessed only when needed during subsequent exploration.

The initial navigation context may still leave some information needs unresolved.
Inspired by prior studies~\cite{DBLP:conf/issta/0002RFR24,DBLP:conf/icse/Ruan0R25}, \tech{} employs a Sufficiency Agent to assess the accumulated context against the information needs identified by the Analysis Agent.
Specifically, an information need is considered satisfied when the retrieved context identifies concrete entities, code locations, and, where necessary, dependency relations that enable the downstream agent to determine \textit{where to inspect}.
For example, an information need concerning the callers of a changed method is considered satisfied when the relevant caller entities and their locations are identified, without requiring their complete implementations.
Let $C^{(t)}$ denote the accumulated context after the $t$-th retrieval iteration and $T$ denote the maximum number of retrieval iterations.
Retrieval terminates when all identified information needs are satisfied or the maximum number of iterations $T$ is reached.
Otherwise, the Analysis Agent reformulates queries for unresolved information needs based on $C^{(t)}$ to guide subsequent retrieval.
This \textit{retrieve-evaluate-refine} loop progressively expands the repository view according to unresolved information needs while limiting redundant context acquisition.

\subsection{Review Knowledge Operationalization}
\label{sec:knowledge_construction}

Repository navigation reveals \textit{where to inspect}, but does not necessarily indicate \textit{what should be examined} or \textit{how it should be verified}.
Existing approaches~\cite{li2026opencodereview,openai2026codexreview,anthropic2026claudecode} mainly rely on training data, retrieved examples, or LLM parametric knowledge, which provide general programming knowledge but limited support for repository-specific conventions, architectural constraints, and business requirements.
Such review criteria are often implicitly captured in historical pull-request reviews, where developers document problematic patterns, required evidence, and conditions for accepting or rejecting similar changes.

Inspired by prior work on distilling software-engineering experience into reusable knowledge~\cite{zhu2025vulinstruct}, \tech{} collects historical review cases from the target and external repositories as the basis for review knowledge operationalization.
These historical reviews are organized into three scopes: repo-specific, repo-pool-general, and cross-repo.
These scopes provide project-specific conventions from the target repository, shared patterns from related repositories, and transferable review mechanisms from external repositories, respectively.
This organization jointly leverages repository-specific practices and broader review knowledge.
However, organizing historical reviews into scopes does not make the underlying diff-comment pairs directly reusable, as they remain highly instance-specific and difficult to generalize.
To address this limitation, \tech{} proposes a progressive operationalization process that transforms concrete review cases into generalized and executable review knowledge.
This process preserves supporting evidence, applicability boundaries, and false-positive conditions while abstracting reusable review mechanisms and executable procedures, thereby constraining knowledge reuse and mitigating over-generalization.

\textbf{Evidence-Preserving Case Construction.}
The first stage converts raw historical reviews into structured review cases, namely \textit{CaseUnits}, while preserving the concrete evidence and applicability constraints required for later abstraction.
A historical review consists of a review comment, its corresponding code change, PR information, and available repository context.
Since a single comment may contain multiple independently triggered and verifiable concerns, the knowledge extraction agent decomposes it into several \textit{CaseUnits} when necessary.
Each \textit{CaseUnit} characterizes a concrete review experience through six review facets: \textit{changed operation}, \textit{trigger code shape}, \textit{risk semantics}, \textit{evidence to verify}, \textit{review intent}, and \textit{boundary conditions}.
Beyond these facets, each \textit{CaseUnit} retains supporting evidence and provenance to its source review; the complete schema is provided in our repository.
These facets support mechanism-oriented abstraction in subsequent stages.
Meanwhile, retained evidence constrains extracted knowledge to patterns supported by historical reviews.
For cases where similar patterns should not trigger review comments, \tech{} constructs corresponding \textit{CounterCaseUnits} to capture applicability boundaries and false-positive signals, which are negative evidence during subsequent abstraction to prevent over-generalization.
To illustrate this process, we consider a code change in Keycloak that introduces \texttt{!m.getDefaultValue().isEmpty()} into a stream filter, where the reviewer raises concerns about a potential null-pointer exception (NPE) if the getter returns null.
Based on this historical review, \tech{} extracts the corresponding review facets to construct the following \textit{CaseUnit}.
For brevity, we present simplified knowledge artifacts in this subsection, with their complete definitions available in our repository.

\begin{knowledgebox}{CaseUnit}{CU-963}{blue}
\small
\renewcommand{\arraystretch}{1.2}

\knowledgefield{Changed operation}{
Add a filter over property mappers.
}

\knowledgefield{Trigger code shape}{
\texttt{m.getDefaultValue().isEmpty()} without a null guard.
}

\knowledgefield{Risk semantics}{
If the getter returns null, the call throws an NPE.
}

\knowledgefield{Evidence to verify}{
The call at diff line 126 and whether the getter can return null.
}

\knowledgefield{Review intent}{
Determine whether \texttt{getDefaultValue()} guarantees non-null returns.
}

\knowledgefield{Boundary conditions}{
No concern if all relevant mapper implementations guarantee non-null returns.
}

\tcblower
\footnotesize
\textbf{Provenance:}
Keycloak PR \#37504, diff line 126 and its review comment.

\end{knowledgebox}

\textbf{Mechanism-oriented Pattern Abstraction.}
Although evidence-preserving cases retain reliable historical review semantics, they remain instance-specific and difficult to reuse.
The second stage therefore abstracts recurring review mechanisms, namely \textit{RuleUnits}, across related cases, with the goal of identifying reusable trigger--risk--evidence relationships rather than grouping cases merely by superficial code similarity (e.g., shared APIs or similar fixes).
Specifically, \tech{} first forms broad candidate groups using coarse issue-type and code-shape constraints to avoid comparing unrelated review cases.
Second, it refines each candidate group by assessing semantic alignment across multiple review facets, including the \textit{trigger code shape}, \textit{risk semantics}, \textit{evidence to verify}, and \textit{review intent}.
Candidate groups containing multiple review mechanisms are further separated, while \textit{CaseUnits} sharing a coherent \textit{trigger--risk--evidence} relationship are generalized into a \textit{RuleUnit}.
Each \textit{RuleUnit} summarizes a generalized review mechanism derived from its supporting \textit{CaseUnits}. 
It describes when the mechanism applies, when it should be suppressed, and the observable signals used to identify the corresponding issue. 
Each \textit{RuleUnit} also retains inspection guidance and provenance linking to supporting \textit{CaseUnits}.
The complete schema and construction are provided in our repository.
To preserve scope-specific applicability, \textit{RuleUnit} construction is performed independently within the repo-specific, repo-pool-general, and cross-repo knowledge scopes.
\textit{CaseUnits} that do not form sufficiently coherent patterns are retained instead of being prematurely generalized, preserving valuable long-tail review experience.
Using the above \textit{CaseUnit}, \tech{} abstracts the mapper-specific concern into a reusable review pattern concerning the invocation of \texttt{isEmpty()} on potentially null getter results, while preserving the associated evidence requirements and applicability boundaries.
The resulting \textit{RuleUnit} is presented below.

\begin{knowledgebox}{RuleUnit}{RU-f1144bf58832}{green}
\small
\renewcommand{\arraystretch}{1.2}

\knowledgefield{Rule}{
Protect potentially null getter results before invoking \texttt{isEmpty()}.
}

\knowledgefield{Trigger signal}{
\texttt{getter().isEmpty()} without an established non-null guarantee.
}

\knowledgefield{Risk mechanism}{
Dereferencing a null result throws an NPE.
}

\knowledgefield{Evidence / inspection guidance}{
Inspect the getter's contract, return paths, and guards at the call site.
}

\knowledgefield{Applicability}{
Applies when a null result can reach the call; suppress if a non-null guarantee or effective guard rules this out.
}

\tcblower
\footnotesize
\textbf{Provenance:}
CU-963, CU-...

\end{knowledgebox}

\textbf{Executable Review Procedure Distillation.}
Although review mechanisms capture reusable review patterns, they remain descriptive knowledge and do not directly specify how agents should execute review procedures.
The final stage therefore distills these mechanisms into executable review procedures, namely \textit{ReviewProcedures}.
However, a single \textit{RuleUnit} may cover multiple independently verifiable review concerns, and directly converting it into one \textit{ReviewProcedure} would couple distinct review behaviors and hinder effective knowledge routing.
Therefore, \tech{} introduces an intermediate \textit{Capability Atom} representation to extract independently routable review capabilities from \textit{RuleUnits}.
For each \textit{RuleUnit}, \tech{} decomposes its review concerns into one or more \textit{Capability Atoms}.
Each \textit{Capability Atom} is represented by four core facets:  \textit{trigger code shape}, \textit{risk type}, \textit{evidence to verify}, and \textit{review intent}.
Applicability boundaries and counter signals are retained as suppression information, which constrains capability activation.
To identify reusable capabilities, \tech{} computes similarity between two \textit{Capability Atoms} $\mathit{CA}_i$ and $\mathit{CA}_j$ by aggregating their facet-level similarities:
\begin{equation}
\begin{aligned}
\operatorname{Sim}(\mathit{CA}_i,\mathit{CA}_j)
=
\operatorname{Sim}_{\mathrm{trigger}}
+
\operatorname{Sim}_{\mathrm{risk}}
+
\operatorname{Sim}_{\mathrm{evidence}}
+
\operatorname{Sim}_{\mathrm{intent}}.
\end{aligned}
\label{eq:capability_similarity}
\end{equation}
Equal weights are assigned to the four facets to capture overall semantic alignment without introducing prior assumptions.
\textit{Capability Atoms} are then clustered within each knowledge scope using HDBSCAN~\cite{DBLP:conf/pakdd/CampelloMS13}.
By clustering at the mechanism level, \tech{} groups different code forms requiring the same reasoning process and evidence procedure, while avoiding incorrect merging of cases that only share APIs, keywords, or fixes.
Each coherent capability cluster is finally distilled into an executable \textit{ReviewProcedure}.
Rather than summarizing historical comments, a \textit{ReviewProcedure} represents a reusable review procedure specifying the \textit{triggering patterns}, \textit{target risks}, \textit{required evidence}, \textit{inspection procedure}, and \textit{suppression conditions}.
It guides agents on what concerns to inspect, what evidence to collect, and how to verify potential issues.
The identity of a \textit{ReviewProcedure} is determined by its \textit{failure mechanism}, \textit{evidence procedure}, and \textit{applicability boundary}.
Therefore, issues with different APIs or code forms can share the same \textit{ReviewProcedure} when they require the same reasoning and evidence procedure, whereas superficially similar issues remain separate when their failure mechanisms differ.
Based on the above \textit{RuleUnit}, \tech{} further operationalizes the null-dereference mechanism into an executable procedure that guides agents to locate the affected call, inspect the getter's contract and return paths, and verify the effectiveness of existing null guards.
The resulting \textit{ReviewProcedure} is presented below.
\begin{knowledgebox}{ReviewProcedure}{RP-312}{orange}
\small
\renewcommand{\arraystretch}{1.2}

\knowledgefield{Triggering Patterns}{
A getter result used as the receiver of \texttt{isEmpty()}.
}

\knowledgefield{Target Risks / Failure Mechanism}{
NPE from a null receiver.
}

\knowledgefield{Inspection / Evidence Procedure}{
(1)~Locate the affected call;
(2)~inspect the getter's contract and feasible return paths;
(3)~verify guards protecting that receiver.
}

\knowledgefield{Required Evidence}{
A feasible null return reaches the call unguarded; missing annotations alone are insufficient.
}

\knowledgefield{Suppression / Applicability Boundary}{
A non-null guarantee or effective guard excludes null at the call; an empty, non-null \texttt{Optional} is also safe.
}

\knowledgefield{Output}{
Comment only on a concrete null risk supported by current-repository evidence.
}

\tcblower
\footnotesize
\textbf{Provenance:}
RU-f1144bf58832, RU-...

\end{knowledgebox}

Overall, through our progressive abstraction, \tech{} transforms historical reviews into knowledge at multiple levels: \textit{CaseUnits} preserve concrete review evidence, \textit{RuleUnits} capture reusable review patterns, and \textit{ReviewProcedures} operationalize these patterns into executable review capabilities.
Together, they form a multi-level review knowledge base for subsequent stages.

\subsection{Knowledge-guided Review Harness}
\label{sec:skill_guided_review}

The preceding mechanisms provide two complementary forms of guidance:
Task-oriented Repository Navigation identifies where repository evidence is likely to reside, whereas Review Knowledge Operationalization provides reusable knowledge about what concerns should be examined and how they can be verified.
However, historical review knowledge should guide inspection rather than serve as evidence that an issue exists in the current repository.
To enforce this separation, \tech{} introduces a Knowledge-guided Review Harness that coordinates review guidance with repository-grounded verification through four stages: diagnosis, knowledge retrieval and routing, isolated review, and comment integration.

Before entering the Harness, \tech{} organizes the review process at the file level, where each changed file is treated as an independent review unit containing the corresponding diff, PR/Issue information, and repository metadata.
This organization reduces interference among unrelated changes, while the complete repository remains accessible through tools for cross-file verification when needed.
Task-oriented Repository Navigation is provided as an MCP tool rather than an additional Harness stage.
At the beginning of a review run, the code agent invokes this tool to obtain a task-oriented repository view before unrestricted exploration, and the navigation context is shared across subsequent Harness stages as repository guidance.

\textbf{S1: Review Diagnosis.}
The first stage of the Harness transforms a code change into a structured review state for subsequent knowledge retrieval, routing, and review execution.
Given the single-file diff, PR/Issue information, and navigation context, the code agent analyzes the modification intent and extracts review-relevant structures and potential risks from diff-affected entities.
These extracted items are organized into a \textit{ReviewBrief}, including six components:
\textit{change intent},
\textit{changed entities},
\textit{changed operations},
\textit{risk types},
\textit{code shapes}, and
\textit{open questions}.
The generated \textit{ReviewBrief} serves as an intermediate diagnosis, not a final review decision.
Since historical review knowledge may not cover all possible issues, the code agent can identify potential concerns via its own knowledge.
These concerns are represented as \textit{open questions} and verified by subsequent stages, providing complementary coverage beyond retrieved \textit{ReviewProcedures}.
To coordinate this information throughout the Harness, \tech{} maintains a persistent \texttt{review\_state} holding intermediate artifacts for subsequent stages, including the review target, \textit{ReviewBrief}, retrieved knowledge, routing decisions, and review outcomes.
This shared state serves as cross‑stage workflow memory and reduces reliance on transient conversational context.

\textbf{S2: Review Knowledge Retrieval and Routing.}
The objective of S2 is to transform the potential review concerns identified in S1 into executable review routes by associating them with relevant historical knowledge and \textit{ReviewProcedures}.
Rather than directly injecting all retrieved knowledge into the agent context, \tech{} selectively retrieves and routes review knowledge according to individual review concerns.

\textit{Historical knowledge retrieval.}
Given the code change and \textit{ReviewBrief}, \tech{} constructs retrieval queries and retrieves relevant \textit{RuleUnits} and \textit{ReviewProcedures} independently from the repo-specific, repo-pool-general, and cross-repo knowledge bases.
To capture both semantic compatibility and exact code-related signals, \tech{} combines semantic and lexical retrieval using weighted Reciprocal Rank Fusion (RRF)~\cite{Cormack_2009}.
Semantic retrieval ranks knowledge items according to the similarity between the query and knowledge descriptions, while lexical retrieval captures exact matches of identifiers, API names, etc.
For a knowledge item $d$, the fused score is:
\begin{equation}
\small
\operatorname{RRF}(d)
=
\frac{1}{k+\operatorname{rank}_{\mathrm{sem}}(d)}
+
\frac{\lambda}
{k+\operatorname{rank}_{\mathrm{lex}}(d)},
\label{eq:rrf}
\end{equation}
where $\operatorname{rank}_{\mathrm{sem}}$ and $\operatorname{rank}_{\mathrm{lex}}$ denote the semantic and lexical ranking positions, respectively, and $\lambda$ controls the contribution of lexical retrieval.
Following prior studies~\cite{Gao_2021,Cormack_2009}, we set $k=60$ and $\lambda=0.5$ to prioritize semantic compatibility while retaining complementary lexical signals.
Based on the fused scores, the top-$H$ \textit{RuleUnits} and top-$S$ \textit{ReviewProcedures} from each knowledge scope are retained as candidates.
\textit{RuleUnits} provide reasoning-level guidance, whereas \textit{ReviewProcedures} provide executable review procedures.
In addition, \textit{ReviewProcedures} associated with the retrieved \textit{RuleUnits} are included to preserve relevant review capabilities that may be missed by direct retrieval.
When utilizing the retrieved knowledge, the agent prioritizes applicable candidates according to their association with the target repository, following the order of repo-specific, repo-pool-general, and cross-repo knowledge.
This allows broader review experience to complement repository-specific knowledge when local experience is insufficient.

\textit{ReviewProcedure routing and route construction.}
To identify applicable capabilities, \tech{} uses a lightweight ReviewProcedure registry containing metadata, including names, descriptions, sources, and supported languages.
Based on the \textit{ReviewBrief}, navigation context, candidate knowledge, and current review state, the agent selects \textit{ReviewProcedures} whose applicability conditions match the identified review concerns.
The corresponding specifications are loaded only after selection, avoiding unnecessary context expansion and interference among unrelated capabilities.
For each review concern, \tech{} then constructs an independent review route that records the selected \textit{ReviewProcedure}, selection rationale, relevant code, required checks, review questions, and required context.
These elements are packaged into an isolated \textit{OperatorBundle}, involving the input and execution requirements of downstream operators.

\textbf{S3--S4: Isolated Review Execution \& Review Comment Integration}.
After receiving isolated review routes from S2, \tech{} performs independent review execution and consolidates validated findings into the final comments.

\textit{Isolated review and candidate generation.}
For each review route, \tech{} launches an independent review-operator agent.
The isolation prevents different review concerns from interfering with each other, as a \textit{ReviewProcedure} targeting one risk pattern may introduce irrelevant assumptions when jointly reasoning with an unrelated \textit{ReviewProcedure}.
Thus, each operator receives only its assigned \textit{OperatorBundle}, while being isolated from other routes and their intermediate reasoning.
The assigned \textit{ReviewProcedure} provides inspection guidance by specifying the risks to examine and evidence to collect.
Each operator must verify whether its trigger conditions hold in the current repository and generate a candidate comment only when sufficient repository evidence supports the claim; otherwise, the concern is discarded.
This design enables knowledge-guided but code-grounded review, where historical knowledge determines \textit{what and how to inspect}, while repository evidence determines \textit{where to inspect}.
Since historical review knowledge cannot cover all issue patterns, \tech{} retains the open questions identified in S1 as complementary review targets.
For open questions uncovered by retrieved \textit{ReviewProcedures}, \tech{} creates a general review route and assigns it to an independent operator.
The operator investigates these concerns using the current repository context and the agent's intrinsic reasoning capability, allowing \tech{} to identify unseen issues outside the knowledge base.

\textit{Review-comment integration.}
After all review operators finish inspections, \tech{} collects candidate issues, comments, target spans, and supporting evidence from different review routes.
Candidate comments referring to the same code location are consolidated, and redundant comments are removed to avoid repetitive feedback.
When multiple routes identify complementary aspects of the same issue, their findings and evidence are merged into a unified review comment with a consistent explanation.
The final comments are organized according to the changed files and returned as the review output.
\section{Experimental Setup}
\label{sec:experimental_setup}

We formulate the following three research questions (RQs):
\begin{itemize}[leftmargin=*]
    \item \textbf{RQ1:} How does \tech{} perform compared to the state-of-the-art baselines?
    \item \textbf{RQ2:} How much does each component contribute to the performance of \tech{}?
    \item \textbf{RQ3:} How does \tech{} perform in human evaluation?
\end{itemize}

\subsection{Dataset}
\label{sec:experimental_dataset}

Our experiments are primarily based on AACR-Bench~\cite{zhang2026aacrbench}, a repository-level benchmark for agentic automated code review.
It contains 200 PRs from 50 repositories across 10 programming languages, together with repository snapshots, PR metadata, and line-level review annotations.
The benchmark includes positive examples corresponding to valid developer-provided review comments and negative examples representing comments that should not be generated, enabling evaluation of review effectiveness and false-positive behavior.
Since \tech{} constructs reusable review knowledge from historical reviews, we temporally split AACR-Bench into knowledge-source and evaluation sets following prior work~\cite{zhang2025laura}.
A global cutoff date of May 20, 2025 assigns approximately 70\% of PRs to knowledge construction and the remaining PRs to evaluation while preserving PR boundaries.
This results in 144 historical PRs and 56 held-out PRs containing 449 positive and 197 negative examples (Table~\ref{tab:dataset_composition}).
To broaden transferable review knowledge, we additionally use ContextCRBench~\cite{hu2026contextcrbench}, which contains contextual review data from 90 repositories across nine programming languages.
We retain only reviews created before the same cutoff date and remove repositories overlapping with AACR-Bench, resulting in 12,273 positive examples from 5,087 PRs across 78 repositories.
Since AACR-Bench is constructed by a shared pool of annotators under a common annotation protocol, its reviews may reflect shared review criteria across repositories.
Accordingly, for a target repository, we construct repo-specific knowledge from its own historical reviews and repo-pool-general knowledge from historical reviews of other repositories within AACR-Bench.
In contrast, ContextCRBench is independently constructed and contains no repositories overlapping with AACR-Bench after filtering, making it a complementary source for cross-repository knowledge construction.

Following Section~\ref{sec:knowledge_construction}, these historical reviews are abstracted into 13,911 \textit{CaseUnits} (including \textit{CounterCaseUnits}), 3,573 \textit{RuleUnits}, and 2,407 \textit{ReviewProcedures} (Table~\ref{tab:knowledge_statistics}) using DeepSeek-V4-Flash.
All historical reviews are used solely for knowledge construction; no evaluation examples are exposed during construction.

\begin{table}[t]

    \centering
    \begin{minipage}[t]{0.48\linewidth}
        \vspace{0pt}
        \centering
        \caption{Overall statistics of datasets}
        \label{tab:dataset_composition}
            
\resizebox{\linewidth}{!}{%
        \begin{tabular}{llrrr}
            \toprule
           {Role} & {Dataset} & {PRs} & {Positive} & {Negative}  \\
            
            \midrule
            \multirow{2}{*}{\makecell[l]{Knowledge\\Source}}
              & ContextCRBench & 5,087 & 12,273 & --  \\
               & AACR-Bench & 144 & 1,056 & 443  \\
              \midrule
            \makecell[l]{Evaluation\\Dataset}
              & AACR-Bench & 56 & 449 & 197  \\
            \bottomrule
        \end{tabular}
        }
        \begin{tablenotes}
  \tiny
\item[*]Each positive/negative example refers to one valid/invalid comment.
\end{tablenotes}
    \end{minipage}
    \hfill
    \begin{minipage}[t]{0.50\linewidth}
        \vspace{0pt}
        \centering
        \caption{Statistics of review knowledge bases}
        \label{tab:knowledge_statistics}
        \resizebox{\linewidth}{!}{%
        \begin{tabular}{llrrr}
    \toprule
    {Scope} &
    {Source} &
    \makecell{{Case}\\{Unit}} &
    \makecell{{Rule}\\{Unit}} &
    \makecell{{Review}\\{Procedure}} \\
    \midrule
    Repo-specific
        & \multirow{2}{*}{AACR-Bench}
        & \multirow{2}{*}{1,135}
        & 285 & 234 \\
    Repo-pool-general
        & & & 375 & 258 \\
    \midrule
    Cross-repo
        & ContextCRBench
        & 12,776 & 2,913 & 1,915 \\
    \midrule
    Total
        & & 13,911 & 3,573 & 2,407 \\
    \bottomrule
\end{tabular}
}
    \end{minipage}
\end{table}

\subsection{Studied LLMs}
\label{sec:studied_llms}

We evaluate \tech{} with three representative commercial LLMs from different providers: \texttt{DeepSeek-\\V4-Flash}~\cite{deepseek2026v4flash}, \texttt{GPT-5.6-Terra}~\cite{openai2026gpt56terra}, and \texttt{Claude-Sonnet-5}~\cite{anthropic2026sonnet5}.
These models cover recent general-purpose LLMs from DeepSeek, OpenAI, and Anthropic, respectively, providing diverse model backbones for evaluating agent-based code review.
Using models from multiple providers allows us to examine the effectiveness of \tech{}  beyond a specific model family.
All models are used without fine-tuning and evaluated under their default configurations.

\subsection{Baselines}
\label{sec:baselines}

Recent code review research has evolved from retrieval- and model-based approaches that generate comments from localized code changes toward agent-based systems capable of repository-level exploration and contextual reasoning.
Therefore, we select recent agentic code review frameworks that provide repository-level interaction during inference as baselines, while excluding earlier approaches that operate on localized code representations without repository exploration:

\begin{itemize}[leftmargin=*,nosep]
    \item \textbf{AACR}~\cite{zhang2026aacrbench} is an agentic code review framework that leverages Claude Code~\cite{anthropic2026claudecode} for autonomous repository exploration through coding-agent tools. We implement AACR following its original workflow to ensure comparability with AACR-Bench.

    \item \textbf{Codex Review}~\cite{openai2026codexreview} is a repository-aware review workflow that analyzes code changes over a specified commit range and generates review findings with corresponding locations. We retain its native model configuration rather than replacing its underlying model, as its review workflow is optimized for the original model, which best reflects its intended capability.
    
    \item \textbf{OpenCodeReview}~\cite{li2026opencodereview} is an agentic review framework that assigns changed files to specialized reviewers and applies reflection to consolidate findings. It incorporates predefined textual review rules based on programming language and file type, providing a comparison between manually specified review knowledge and our automatically constructed review knowledge.

\end{itemize}
For a controlled comparison, each framework receives the same repository snapshot at the target commit, PR information, and source-to-target commit range.
Although \tech{} internally organizes review execution at the file level, all approaches receive identical PR-level inputs and repository access; this organization does not provide additional information unavailable to baselines.
The frameworks may inspect the repository through their native read-only tools, but cannot access reference comments, evaluator artifacts, or information from other PR splits.
We preserve each framework's native review workflow and only convert final outputs into  AACR-Bench comment format; no generated comments are removed through matching with reference comments.

\subsection{Evaluation Metrics}
\label{sec:evaluation_metrics}

\begin{table}[t]
    \centering
    \caption{Adjusted Human Evaluation Categories}
    \label{tab:rq4_human_metric}
    \footnotesize
    \begin{tabular}{l|m{0.82\linewidth}}
        \toprule
        {Category} & {Description} \\
        \midrule
        Instrumental (I) &
        The review fully addresses all issues identified in the reference comments or provides equivalent solutions, with no substantial errors. \\
        
        \midrule
        Helpful (H) &
        The review provides valid, relevant, and useful feedback but does not meet the Instrumental criterion.
        It may partially address reference issues or identify valid issues beyond the reference comments. \\
        \midrule
        Uncertain (U) &
        The validity or usefulness of the review cannot be sufficiently determined based on the available code, repository context, and supporting evidence. \\
        \midrule
        Misleading (M) &
        The review directly contradicts the reference comments, contains substantially incorrect findings or misleading suggestions, or provides irrelevant, incomprehensible, or otherwise meaningless feedback. \\
        \bottomrule
    \end{tabular}
\end{table}

\smallskip
\noindent
\textbf{LLM Evaluation.} We follow the PR-level evaluation protocol of AACR-Bench~\cite{zhang2026aacrbench} and report Precision, Recall, and F1 at both line and semantic levels.
Let $N_{\mathrm{gen}}$ and $N_{\mathrm{ref}}$ denote the numbers of generated comments and reference comments, respectively.
A \textit{line hit} requires a generated comment to match the location of a reference comment according to AACR-Bench, while a \textit{semantic hit} additionally requires the two comments to express the same underlying issue.
We denote the corresponding matched pairs as $N_{\mathrm{hit}}^{\mathrm{line}}$ and $N_{\mathrm{hit}}^{\mathrm{sem}}$, where each reference comment can be matched at most once.
We additionally report the \textit{Generation Rate}, defined as $N_{\mathrm{gen}}/N_{\mathrm{ref}}$, to characterize relative output volume.
For $x\in\{\mathrm{line},\mathrm{sem}\}$, Precision, Recall, and F1 are computed as $P_x=N_{\mathrm{hit}}^{x}/N_{\mathrm{gen}}$, $R_x=N_{\mathrm{hit}}^{x}/N_{\mathrm{ref}}$, and $F1_x=2P_xR_x/(P_x+R_x)$.
Line-level metrics measure localization correctness, whereas semantic-level metrics additionally assess whether generated comments identify the correct review concerns.
We use semantic F1 as the primary effectiveness metric, retaining line-level metrics to distinguish localization errors from semantic errors.
Following AACR-Bench, which adopts an LLM-based semantic evaluator, we use DeepSeek-V4-Flash to determine whether a location-matched generated comment expresses the same underlying concern or suggestion as the reference comment.

\smallskip
\noindent
\textbf{Human Evaluation.}
LLM-based evaluation may not adequately assess the practical usefulness of generated review comments, particularly when valid findings are absent from reference comments.
Therefore, we also conduct a human evaluation in RQ3.
Following the existing comment-usefulness protocol~\cite{zhang2025laura}, we adapt its evaluation categories to our task (Table~\ref{tab:rq4_human_metric}).
Since reference comments may not cover all valid issues in a code change, relying solely on reference overlap may underestimate the usefulness of generated reviews.
Therefore, we extend the definition of \textit{Helpful} to include not only reviews that partially address reference issues but also those that identify valid and useful issues beyond the reference comments.
Accordingly, we redefine \textit{Uncertain} to capture reviews whose validity or usefulness cannot be sufficiently determined from the available code and repository evidence, rather than those that simply lack reference overlap.
Let $N_{\mathrm{I}}$, $N_{\mathrm{H}}$, $N_{\mathrm{U}}$, and $N_{\mathrm{M}}$ denote the numbers of reviews rated as Instrumental, Helpful, Uncertain, and Misleading, respectively, and let $N=N_{\mathrm{I}}+N_{\mathrm{H}}+N_{\mathrm{U}}+N_{\mathrm{M}}$.
We report four metrics:
\textit{I-Score} ($N_{\mathrm{I}}/N\times100\%$) measures the proportion of reviews that fully and correctly address reference issues;
\textit{IH-Score} ($(N_{\mathrm{I}}+N_{\mathrm{H}})/N\times100\%$) measures the overall usefulness of generated reviews;
\textit{U-Score} ($N_{\mathrm{U}}/N\times100\%$) measures the proportion of reviews whose validity or usefulness cannot be sufficiently determined from the available evidence;
and \textit{M-Score} ($N_{\mathrm{M}}/N\times100\%$) measures the proportion of misleading reviews that contain incorrect findings or suggestions or fail to provide meaningful feedback.
Higher I-Score and IH-Score indicate greater review usefulness, while a lower M-Score indicate fewer misleading reviews.

\subsection{Implementation and Environment}
\label{sec:implementation}

We implement \tech{} as an extension of a code-agent framework and use Claude Code as the execution environment.
All experiments are conducted on a Linux server with 512 GB of memory running Ubuntu 20.04.2.
Following existing works~\cite{li2026revagent, DBLP:journals/tse/LiWDWYC26},
for similarity calculation in \tech{}, semantic similarity is computed by encoding queries and knowledge descriptions with CodeT5+~\cite{wang2023codet5plus} and calculating cosine similarity between their embeddings, while lexical similarity is computed using BM25~\cite{DBLP:journals/ftir/RobertsonZ09}.
The agent can dynamically specify the retrieval parameters according to the current review task when invoking the corresponding MCP tools.
For repository navigation, the semantic retrieval size $K$ and the maximum number of retrieval iterations $T$ both default to 5.
For review knowledge retrieval, the numbers of retrieved \textit{RuleUnits} ($H$) and \textit{ReviewProcedures} ($S$) default to 12 and 50, respectively.
We use the same frozen knowledge bases for all \tech{} experiments across different model backbones.
More details on implementation configurations and hyperparameters are available in our materials.
\section{Results}
\label{sec:results}

\subsection{RQ1: Comparison with Baselines}
\label{sec:rq1}

\begin{table}[t]
    \caption{Overall performance of \tech{} and baselines on the positive test partition}
    \label{tab:rq1_overall}
    \centering
    \resizebox{\textwidth}{!}{%
    \begin{tabular}{llrrrrrrrrrr}
        \toprule
        \multirow{2}{*}{Method}& \multirow{2}{*}{LLM} & \multirow{2}{*}{Gen.} & \multirow{2}{*}{Gen. Rate} & \multicolumn{4}{c}{Semantic-level} & \multicolumn{4}{c}{Line-level} \\
        \cmidrule(lr){5-8}\cmidrule(lr){9-12}
        & & & & \multicolumn{1}{c}{Hits} & \multicolumn{1}{c}{P} & \multicolumn{1}{c}{R} & \multicolumn{1}{c}{F1} & \multicolumn{1}{c}{Hits} & \multicolumn{1}{c}{P} & \multicolumn{1}{c}{R} & \multicolumn{1}{c}{F1} \\
        \midrule
        Codex Review & GPT & 65 & 14.48\% & 25 & \textbf{38.46\%} & 5.57\% & 9.73\% & 36 & \textbf{55.38\%} & 8.02\% & 14.01\% \\
        \midrule
         & DeepSeek & 216 & 48.11\% & 25 & 11.57\% & 5.57\% & 7.52\% & 58 & 26.85\% & 12.92\% & 17.44\% \\
        AACR & GPT & 50 & 11.14\% & 15 & 30.00\% & 3.34\% & 6.01\% & 22 & 44.00\% & 4.90\% & 8.82\% \\
         & Claude & 301 & 67.04\% & 36 & 11.96\% & 8.02\% & 9.60\% & 80 & 26.58\% & 17.82\% & 21.33\% \\
        \midrule
         & DeepSeek & 176 & 39.20\% & 52 & 29.55\% & 11.58\% & 16.64\% & 78 & 44.32\% & 17.37\% & 24.96\% \\
        OpenCodeReview & GPT & 254 & 56.57\% & 39 & 15.35\% & 8.69\% & 11.10\% & 55 & 21.65\% & 12.25\% & 15.65\% \\
         & Claude & 469 & 104.45\% & 87 & 18.55\% & 19.38\% & 18.95\% & \textbf{175} & 37.31\% & \textbf{38.98\%} & 38.13\% \\
        \midrule
         & DeepSeek & 255 & 56.79\% & 78 & 30.59\% & 17.37\% & 22.16\% & 125 & 49.02\% & 27.84\% & 35.51\% \\
        \tech{} & GPT & 171 & 38.08\% & 52 & 30.41\% & 11.58\% & 16.77\% & 81 & 47.37\% & 18.04\% & 26.13\% \\
         & Claude & 270 & 60.13\% & \textbf{101} & 37.41\% & \textbf{22.49\%} & \textbf{28.09\%} & 149 & 55.19\% & 33.18\% & \textbf{41.45\%} \\
        \bottomrule
    \end{tabular}}

\end{table}

\textbf{Analysis.}
We compare \tech{} with three state-of-the-art agentic code review frameworks in Section~\ref{sec:baselines}.
For a fair comparison, \tech{}, AACR, and OpenCodeReview are instantiated with the three LLMs introduced in Section~\ref{sec:studied_llms}, while Codex Review is evaluated with its native LLM configuration.
To evaluate the effectiveness of \tech{}, we analyze the results from three perspectives:
We first measure overall performance on the positive partition using the semantic and line-level metrics described in Section~\ref{sec:evaluation_metrics}. 
We then partition the positive examples into four issue categories reported by AACR-Bench to investigate whether improvements generalize across various review issue types.
Finally, we evaluate on the negative partition to analyze false-positive behavior.

\smallskip
\noindent
\textbf{Results.}
Table~\ref{tab:rq1_overall} reports the overall comparison results.
\ul{In terms of overall review effectiveness}, \tech{} consistently achieves higher semantic-level and line-level F1 than compared agentic review frameworks across all three LLM backbones.
Specifically, averaged across the three LLMs, \tech{} outperforms the strongest baseline under the same LLM backbone by 44.2\% and 39.3\%, respectively.
The performance gap between \tech{} and AACR, both built upon Claude Code, demonstrates the proposed repository navigation and review-knowledge mechanisms provide additional benefits beyond the default exploration workflow.
Codex Review achieves relatively high precision with GPT-5.6-Terra but generates substantially fewer comments, resulting in limited recall and lower overall F1, which reflects a more conservative review strategy.
Compared with OpenCodeReview, \tech{} achieves more semantic hits across all three backbones, indicating more accurate issue identification.
Although OpenCodeReview obtains more line-level matches with Claude-Sonnet-5, it generates more comments, resulting in lower precision and F1.
This suggests that OpenCodeReview improves coverage partly through more aggressive comment generation, whereas \tech{} achieves a better balance between issue coverage and comment selectivity.

\begin{table}[t]
    \caption{The Recall of \tech{} and baselines in each issue category}
    \label{tab:rq1_category}
    \centering
    \resizebox{\textwidth}{!}{%
    \begin{tabular}{llcccccccc}
        \toprule
        \multirow{2}{*}{Method} & \multirow{2}{*}{LLM}
          & \multicolumn{2}{c}{Code Defect (209)}
          & \multicolumn{2}{c}{Maintainability \& Readability (184)}
          & \multicolumn{2}{c}{Performance Issue (35)}
          & \multicolumn{2}{c}{Security Vulnerability (21)} \\
        \cmidrule(lr){3-4}\cmidrule(lr){5-6}\cmidrule(lr){7-8}\cmidrule(lr){9-10}
        & & \multicolumn{1}{c}{Semantic}
          & \multicolumn{1}{c}{Line}
          & \multicolumn{1}{c}{Semantic}
          & \multicolumn{1}{c}{Line}
          & \multicolumn{1}{c}{Semantic}
          & \multicolumn{1}{c}{Line}
          & \multicolumn{1}{c}{Semantic}
          & \multicolumn{1}{c}{Line} \\
        \midrule
        Codex Review & GPT & 10.53\% & 12.44\% & 0.54\% & 2.72\% & 5.71\% & 8.57\% & 0.00\% & 9.52\% \\
        \midrule
         & DeepSeek & 5.74\% & 11.48\% & 5.98\% & 15.76\% & 0.00\% & 5.71\% & 9.52\% & 14.29\% \\
         AACR & GPT & 4.78\% & 6.22\% & 1.09\% & 2.17\% & 5.71\% & 5.71\% & 4.76\% & 14.29\% \\
         & Claude & 6.70\% & 15.79\% & 9.24\% & 17.93\% & 5.71\% & 22.86\% & 14.29\% & 28.57\% \\
        \midrule
         & DeepSeek & 12.92\% & 17.22\% & 9.24\% & 17.39\% & 14.29\% & 14.29\% & 14.29\% & 23.81\% \\
         OpenCodeReview & GPT & 14.83\% & 17.22\% & 3.26\% & 8.15\% & 2.86\% & 5.71\% & 4.76\% & 9.52\% \\
         & Claude & 24.40\% & 42.58\% & 16.30\% & 34.24\% & 5.71\% & 34.29\% & 19.05\% & 52.38\% \\
        \midrule
         & DeepSeek & 21.53\% & 31.58\% & 14.67\% & 26.09\% & 5.71\% & 14.29\% & 19.05\% & 28.57\% \\
         \tech{} & GPT & 15.31\% & 22.97\% & 6.52\% & 10.87\% & 17.14\% & 20.00\% & 9.52\% & 28.57\% \\
         & Claude & 26.32\% & 33.01\% & 18.48\% & 34.24\% & 22.86\% & 25.71\% & 19.05\% & 38.10\% \\
        \bottomrule
    \end{tabular}}
    \vspace{2pt}
    \parbox{\textwidth}{\scriptsize Numbers in parentheses after each category indicate their counts in the positive test partition.}
\end{table}

\ul{In terms of model diversity}, we observe that Claude-Sonnet-5 achieves the strongest overall performance among the evaluated models.
This is particularly evident in \tech{} and OpenCodeReview, where stronger reasoning allows the agents to better exploit repository context and review guidance.
Nevertheless, \tech{} still achieves superior F1 performance, demonstrating that the proposed repository navigation and review knowledge mechanisms can effectively improve strong coding agents rather than merely benefiting weaker backbones.
Meanwhile, GPT-5.6-Terra exhibits a more selective review behavior, generating fewer comments while maintaining relatively high precision.
These observations indicate that different LLM backbones exhibit different coverage--selectivity preferences, while repository navigation and reusable review knowledge provide complementary benefits beyond intrinsic model capabilities.

\ul{In terms of issue category-wise performance}, Table~\ref{tab:rq1_category} shows that the gains of \tech{} are not limited to specific issue types.
Across the 24 backbone--category--metric comparisons, \tech{} achieves the best result in 17 cases and ties for best in three others.
For the largest category, Code Defect, \tech{} achieves the highest semantic-level recall across all three backbones, outperforming the strongest baseline under the same backbone by 25.9\% on average.
For Maintainability \& Readability, \tech{} achieves the highest semantic-level recall across all three backbones. For Performance Issue, \tech{} achieves the best semantic-level results with GPT-5.6-Terra and Claude-Sonnet-5, while remaining behind OpenCodeReview with DeepSeek-V4-Flash. For Security Vulnerability, \tech{} achieves the best semantic-level results with DeepSeek-V4-Flash and GPT-5.6-Terra, while tying with OpenCodeReview under Claude-Sonnet-5.
OpenCodeReview remains competitive in line-level recall, particularly with Claude-Sonnet-5, where it achieves higher recall than \tech{} for Code Defect, Performance Issue, and Security Vulnerability, while matching it for Maintainability \& Readability.
Overall, manually designed rules remain effective for well-defined review scenarios, while \tech{} provides broader and more adaptive coverage across heterogeneous issue categories without category-specific rules.

\ul{In terms of false-positive behavior}, Table~\ref{tab:rq1_negative} evaluates the ability of each approach to avoid generating unsupported review comments.
Unlike the positive partition, this evaluation focuses on reducing incorrect findings rather than maximizing comment coverage.
Therefore, the results should be interpreted together with the positive-partition performance to examine the trade-off between issue discovery and selectivity.
Compared with OpenCodeReview, \tech{} reduces generated comments by 55.0\% and 67.9\%, and semantic false matches by 33.3\% and 35.5\%, under GPT-5.6-Terra and Claude-Sonnet-5, respectively.
GPT-5.6-Terra exhibits the most selective behavior across the evaluated frameworks, consistent with its higher precision on the positive partition.
Overall, \tech{} reduces the number of generated comments semantically matching known invalid reference comments while maintaining higher effectiveness on the positive partition.
\finding{
    \textbf{Answering RQ1:}~ 
    \tech{} improves overall semantic- and line-level F1 by 44.2\% and 39.3\% on average across three LLM backbones and demonstrates broad effectiveness across diverse issue categories, while maintaining a favorable balance between valid issue discovery and unsupported comment generation.
    }

\subsection{RQ2: Ablation Experiment}
\label{sec:rq2}

\begin{table}[t]
    \caption{Performance of \tech{} and baselines on the negative test partition}
    \label{tab:rq1_negative}
    \centering
    \resizebox{0.62\columnwidth}{!}{%
    \begin{tabular}{llrrrr}
        \toprule
        Method & LLM & Gen. & Gen. Rate (\%) & Sem. Hits & Line Hits \\
        \midrule
        Codex Review & GPT & 29 & 14.72\% & 2 & 9 \\
        \midrule
         & DeepSeek & 223 & 113.20\% & 13 & 42 \\
        AACR & GPT & 33 & 16.75\% & 0 & 3 \\
         & Claude & 235 & 119.29\% & 13 & 33 \\
        \midrule
         & DeepSeek & 135 & 68.53\% & 12 & 33 \\
        OpenCodeReview & GPT & 151 & 76.65\% & 9 & 20 \\
         & Claude & 393 & 199.49\% & 31 & 72 \\
        \midrule
         & DeepSeek & 131 & 66.50\% & 19 & 49 \\
        \tech{} & GPT & 68 & 34.52\% & 6 & 22 \\
         & Claude & 126 & 63.96\% & 20 & 46 \\
        \bottomrule
    \end{tabular}}
    \vspace{2pt}
    \parbox{\columnwidth}{\scriptsize
    \centering
    The Hits count generated comments matching invalid review comments; lower values indicate better false-positive control.
    }

\end{table}

\textbf{Analysis.}
To understand the contribution of individual components in \tech{}, we conduct an ablation study under the same evaluation setting as RQ1.
Although Claude-Sonnet-5 achieves the strongest overall performance in Section~\ref{sec:rq1}, we select DeepSeek-V4-Flash as the backbone for ablation experiments because it provides a better balance between review capability and inference cost, which is important for repeated component-level evaluations.
Specifically, we investigate the contributions of four aspects of the online review process: repository navigation, review diagnosis, knowledge utilization, and isolated review execution.
Since offline knowledge operationalization supports online review through the resulting review knowledge, we evaluate knowledge construction and utilization jointly, while examining the fidelity of knowledge operationalization separately in Section~\ref{sec:discussion}.
The compared variants are:
\begin{itemize}[leftmargin=10pt,nosep]
    \item \textit{w/o Navigation} removes Task-Oriented Repository Navigation, requiring the agent to explore the repository without the task-oriented repository view.

    \item \textit{w/o Hybrid Retrieval} removes semantic retrieval from Task-Oriented Repository Navigation, retaining only structural retrieval to assess the benefit of hybrid retrieval.
    
    \item \textit{w/o Diagnosis} removes Review Diagnosis, requiring the agent to retrieve review knowledge directly from the code change without constructing the ReviewBrief or open questions.
    
    \item \textit{w/o Knowledge} removes Review Knowledge Retrieval and Routing, leaving review operators to investigate the diagnosed concerns based on repository context and intrinsic model reasoning.
    
    \item \textit{w/o Isolation} removes isolated operator execution and lets the main agent jointly reason over all review directions.
\end{itemize}

In addition, a recent agentic review framework has introduced additional verification mechanisms to improve comment precision~\cite{li2026opencodereview}.
To further examine whether a secondary verification pass improves review reliability, we construct the following variant:
\begin{itemize}[leftmargin=10pt,nosep]
\item \textit{w/ Verification} adds a secondary verification pass after candidate generation, which re-examines generated findings against repository evidence before producing the final review comments.
\end{itemize}
All variants use the same dataset, model configuration, and evaluation protocol as the full \tech{} in RQ1 to ensure a fair comparison.

\begin{table}[t]
    \caption{Performance of \tech{} and its variants on DeepSeek-V4-Flash}
    \label{tab:rq2_ablation}
    \centering
    \setlength{\tabcolsep}{3.5pt}
    \resizebox{1\textwidth}{!}{%
    \begin{tabular}{lrrr lllr lll}
        \toprule
        \multirow{2}{*}{Method} & \multirow{2}{*}{Gen.} & \multirow{2}{*}{Gen. Rate} & \multicolumn{4}{c}{Semantic} & \multicolumn{4}{c}{Line} \\
        \cmidrule(lr){4-7}\cmidrule(lr){8-11}
        & & & \multicolumn{1}{c}{Hits} & \multicolumn{1}{c}{P} & \multicolumn{1}{c}{R} & \multicolumn{1}{c}{F1} & \multicolumn{1}{c}{Hits} & \multicolumn{1}{c}{P} & \multicolumn{1}{c}{R} & \multicolumn{1}{c}{F1} \\
        \midrule
        \tech{} 
        & 255 & \textbf{56.79\%} 
        & \textbf{78} & 30.59\% & \textbf{17.37\%} & \textbf{22.16\%}
        & \textbf{125} & 49.02\% & \textbf{27.84\%} & 35.51\% \\
        \midrule
        \textit{w/o Navigation} 
        & 92 & 20.49\%
        & 36 & 39.13\% ($\uparrow$27.9\%) & 8.02\% ($\downarrow$53.8\%) & 13.31\% ($\downarrow$39.9\%)
        & 58 & 63.04\% ($\uparrow$28.6\%) & 12.92\% ($\downarrow$53.6\%) & 21.44\% ($\downarrow$39.6\%) \\

        \textit{w/o Hybrid Retrieval} 
        & 102 & 22.72\%
        & 30 & 29.41\% ($\downarrow$3.8\%) & 6.68\% ($\downarrow$61.5\%) & 10.89\% ($\downarrow$50.9\%)
        & 69 & 67.65\% ($\uparrow$38.0\%) & 15.37\% ($\downarrow$44.8\%) & 25.05\% ($\downarrow$29.5\%) \\

        \textit{w/o Diagnosis} 
        & 112 & 24.94\%
        & 45 & 40.18\% ($\uparrow$31.4\%) & 10.02\% ($\downarrow$42.3\%) & 16.04\% ($\downarrow$27.6\%)
        & 67 & 59.82\% ($\uparrow$22.0\%) & 14.92\% ($\downarrow$46.4\%) & 23.89\% ($\downarrow$32.7\%) \\

        \textit{w/o Knowledge} 
        & 53 & 11.80\%
        & 26 & \textbf{49.06\%} ($\uparrow$60.4\%) & 5.79\% ($\downarrow$66.7\%) & 10.36\% ($\downarrow$53.3\%)
        & 36 & \textbf{67.92\%} ($\uparrow$38.6\%) & 8.02\% ($\downarrow$71.2\%) & 14.34\% ($\downarrow$59.6\%) \\

        \textit{w/o Isolation} 
        & 192 & 42.76\%
        & 52 & 27.08\% ($\downarrow$11.5\%) & 11.58\% ($\downarrow$33.3\%) & 16.22\% ($\downarrow$26.8\%)
        & 84 & 43.75\% ($\downarrow$10.8\%) & 18.71\% ($\downarrow$32.8\%) & 26.21\% ($\downarrow$26.2\%) \\
        \midrule
        \textit{w/ Verification}
        & 224 & 49.89\%
        & 68 & 30.36\% ($\downarrow$0.8\%) & 15.14\% ($\downarrow$12.8\%) & 20.21\% ($\downarrow$8.8\%)
        & 123 & 54.91\% ($\uparrow$12.0\%) & 27.39\% ($\downarrow$1.6\%) & \textbf{36.55\%} ($\uparrow$2.9\%) \\
        \bottomrule
    \end{tabular}}
    \vspace{2pt}
    \parbox{\columnwidth}{\scriptsize
    \centering
    \parbox{\textwidth}{\scriptsize
Numbers in parentheses indicate the relative increase ($\uparrow$) or decrease ($\downarrow$) compared with the original \tech{}.
}
    }
\end{table}

\smallskip
\noindent
\textbf{Results.}
As shown in Table~\ref{tab:rq2_ablation}, removing any major component consistently degrades both semantic- and line-level effectiveness.
Compared with the complete \tech{}, semantic F1 drops by 26.8\%--53.3\%, and line-level F1 decreases by 26.2\%--59.6\%.
These results demonstrate that repository navigation, hybrid retrieval, review diagnosis, historical review knowledge, and isolated execution provide complementary benefits for agentic code review.
Among all variants, \textit{w/o Knowledge} causes the largest degradation, reducing semantic and line-level F1 by 53.3\% and 59.6\%, respectively.
This highlights the importance of review knowledge retrieval and routing for identifying repository-specific review concerns.
Removing other components also causes substantial performance drops.
To further assess the effectiveness of repository navigation, we compare the average number of exploration-related tool calls (i.e., Read, Grep, Glob, and Bash) with and without the navigation component.
Compared with \textit{w/o Navigation}, the complete \tech{} reduces the average number of exploration-related tool calls from 67.93 to 48.69.
Together with the improvements in semantic- and line-level F1, these results suggest that task-oriented repository navigation enables more efficient repository exploration while improving review effectiveness.
Interestingly, most variants achieve higher precision than the complete \tech{} but substantially lower recall.
This occurs because they generate fewer comments and adopt a more conservative review strategy, resulting in fewer valid findings as well as fewer incorrect predictions.
Therefore, the precision improvement does not translate into better overall effectiveness.
In contrast, \textit{w/o Isolation} reduces both precision and recall, suggesting that jointly reasoning over heterogeneous review directions weakens review reliability.
In addition, adding secondary verification exhibits a different trade-off:
\textit{w/ Verification} generates fewer comments and achieves higher line-level precision and F1, but lower semantic F1.
This suggests that stricter evidence filtering can suppress unsupported findings while also reducing valid issue coverage.
Therefore, secondary verification provides a precision-oriented mechanism for controlling unsupported comments, but introduces a trade-off between precision and coverage.
\finding{
    \textbf{Answering RQ2:}~
    Each component contributes positively to the performance of \tech{}, with review knowledge retrieval and routing showing the largest impact, while secondary verification improves localization precision at the cost of reduced issue coverage.
}

\begin{table}[t]
    \centering
    \caption{Results of the human evaluation}
    \label{tab:rq4_human}
    \small
    \setlength{\tabcolsep}{10pt}
    \resizebox{0.75\linewidth}{!}{%
        \begin{tabular}{lrrrr}
            \toprule
            Method & I-Score & IH-Score & U-Score & M-Score \\
            \midrule
            Codex Review   & 4.62\% & 43.08\% & 55.38\% & 1.54\% \\
            AACR           & 4.00\% & 38.00\% & 60.00\% & 2.00\% \\
            OpenCodeReview & 7.09\% & 39.76\% & 58.66\% & 1.57\% \\
            \tech{}        & 11.11\% & 56.14\% & 42.11\% & 1.75\% \\
            \bottomrule
        \end{tabular}
    }
\end{table}

\subsection{RQ3: Human Evaluation}
\label{sec:rq4}

\textbf{Analysis.}
Automatic matching only measures agreement with existing reference comments and cannot fully assess the practical usefulness of generated review comments.
Therefore, we conduct a human evaluation following the evaluation criteria introduced in Section~\ref{sec:evaluation_metrics}.
To control for differences in backbone capability, we evaluate the GPT-5.6-Terra versions of \tech{} and three baselines.
Specifically, we evaluate all 540 review comments generated by the four approaches on the positive test partition, including 65 from Codex Review, 50 from AACR, 254 from OpenCodeReview, and 171 from \tech{}.
For each generated comment, evaluators receive the corresponding code diff, reference comments, and the anonymized generated comment.
Each generated comment is individually assigned one of the four usefulness categories defined in Table~\ref{tab:rq4_human_metric}.
Evaluators assess the validity and usefulness of generated comments based on the available evidence, allowing valid findings beyond the reference comments to be recognized.
We report I-Score, IH-Score, U-Score, and M-Score to characterize review effectiveness, usefulness, uncertainty, and misleading feedback, respectively.
We recruited two participants with over five years of development experience, neither of whom is a co-author of this paper.
Before evaluation, they attended a briefing session and jointly annotated a pilot set to calibrate the evaluation criteria.
The evaluation was conducted over multiple sessions to reduce fatigue.
Both evaluators independently annotated all data, and their agreement was measured using Cohen's Kappa.
Disagreements were resolved through discussion with an additional arbiter.

\smallskip
\noindent
\textbf{Results.}
Table~\ref{tab:rq4_human} summarizes the human evaluation results.
\tech{} achieves the highest I-Score and IH-Score among all evaluated approaches, with a Cohen's kappa of 0.766 indicating substantial inter-rater agreement.
Specifically, \tech{} achieves an I-Score of 11.11\% and an IH-Score of 56.14\%, outperforming the strongest baseline for each metric by 4.02 and 13.06 percentage points, respectively.
These results indicate that combining repository navigation with reusable review knowledge helps generate more relevant and useful review comments.
Interestingly, although \tech{} generates 32.68\% fewer comments than OpenCodeReview, it produces a comparable number of useful comments and slightly more Instrumental comments.
This suggests that \tech{} maintains substantial coverage of useful findings while generating more selective feedback.
Moreover, \tech{} achieves the lowest U-Score of 42.11\%, indicating that a larger proportion of its generated comments can be assessed with sufficient confidence based on the available evidence.
All approaches exhibit relatively low M-Scores, ranging from 1.54\% to 2.00\%.
\tech{} achieves an M-Score of 1.75\%, remaining comparable to the baselines despite its substantially higher IH-Score.
Overall, these results suggest that \tech{} improves the practical usefulness of generated review comments while maintaining a low proportion of misleading feedback.
\finding{
    \textbf{Answering RQ3:}~ 
     \tech{} achieves the highest I-Score and IH-Score, improving overall review usefulness by 13.06 percentage points over the strongest baseline while reducing uncertain reviews and maintaining a low proportion of misleading feedback.
    }


\section{Discussion}
\label{sec:discussion}


\begin{table}[t]
    \caption{Fidelity of the knowledge-abstraction pipeline}
    \label{tab:discussion_fidelity}
    \centering
    \resizebox{1\columnwidth}{!}{%
    \begin{tabular}{lcccc}
        \toprule
        & $\textit{Raw Case} \rightarrow \textit{CaseUnit}$ & $\textit{CaseUnit} \rightarrow \textit{RuleUnit}$ & $\textit{RuleUnit} \rightarrow \textit{ReviewProcedure}$ & \textit{Strict Chain} \\
        \midrule
        Faithful   & 340 & 352 & 365 & 307 \\
        Unfaithful & 44  & 32  & 19  & 77  \\
        \midrule
        Transition Fidelity   & 88.54\% & 91.67\% & 95.05\% & 79.95\% \\
        \bottomrule
    \end{tabular}}
\end{table}

\smallskip
\noindent
\textbf{Fidelity of Review Knowledge Operationalization.}
RQ2 demonstrates the effectiveness of operationalized review knowledge, but does not reveal whether the transformation preserves the semantics and evidence of historical reviews.
We therefore manually evaluate 384 non-overlapping provenance chains (achieving a 95\% confidence level~\cite{li2026revagent}) by sampling distinct ReviewProcedures from the three knowledge scopes and tracing them back to their source review cases, following the evaluation protocol in Section~\ref{sec:rq4}.
A transition is considered faithful if the abstraction remains supported by its upstream evidence.
The evaluators achieve a Cohen's kappa of 0.8167.
As shown in Table~\ref{tab:discussion_fidelity}, Transition Fidelity improves from 88.54\% for \textit{Raw Case} $\rightarrow$ \textit{CaseUnit} to 91.67\% for \textit{CaseUnit} $\rightarrow$ \textit{RuleUnit} and 95.05\% for \textit{RuleUnit} $\rightarrow$ \textit{ReviewProcedure}, while 79.95\% of chains remain faithful end to end.
Most failures occur at a single stage, with CaseUnit construction being the primary bottleneck.
This indicates that transforming context-dependent review discussions into self-contained cases is more challenging than later abstraction stages.
Qualitative analysis further shows that deviations introduced during early abstraction may propagate to higher-level knowledge representations, highlighting the importance of source alignment during initial knowledge extraction.

To further investigate the relationship between knowledge fidelity and review effectiveness, we trace the sampled knowledge chains to their associated ReviewProcedures and final generated comments across the three LLM backbones.
Faithful chains are associated with 53, 31, and 16 generated comments under DeepSeek-V4-Flash, Claude-Sonnet-5, and GPT-5.6-Terra, respectively, whereas unfaithful chains are associated with 19, 11, and 2 comments.
There is no overlap between the comments associated with faithful and unfaithful chains.
Overall, 25 of the 100 comments associated with faithful chains and 7 of the 32 comments associated with unfaithful chains achieve semantic matches, corresponding to semantic precision values of 25.00\% and 21.88\%, respectively.
These results indicate a modest difference in reference-matching performance between the two groups.
These results suggest that partially unfaithful knowledge can still provide useful review guidance, as reflected by its relatively comparable semantic precision.
This may be attributed to the valid knowledge retained during abstraction and the agents' ability to reason over current repository evidence.
Overall, while higher-level knowledge representations facilitate reuse and execution, abstraction may introduce semantic deviations.
Future work should focus on improving the fidelity of knowledge construction and mitigating semantic deviations throughout the abstraction process.

\begin{table}[t]
    \caption{Performance of \tech{} and baselines on repositories
    with and without historical PRs}
    \label{tab:discussion_historical_knowledge}
    \centering
    \resizebox{\textwidth}{!}{%
    \begin{tabular}{lllrrrrrrrrr}
        \toprule
        \multirow{2}{*}{Repository Group}
        & \multirow{2}{*}{Method}
        & \multirow{2}{*}{LLM}
        & \multirow{2}{*}{Gen.}
        & \multicolumn{4}{c}{Semantic-level}
        & \multicolumn{4}{c}{Line-level} \\
        \cmidrule(lr){5-8}\cmidrule(lr){9-12}
        & & & & Hits & P & R & F1 & Hits & P & R & F1 \\
        \midrule
        \multirow{10}{*}{\makecell[l]{\textit{w/ History} (352)}}
        & Codex Review & GPT & 48
        & 20 & 41.67\% & 5.68\% & 10.00\%
        & 28 & 58.33\% & 7.95\% & 14.00\% \\
        \cmidrule(lr){2-12}
        & & DeepSeek & 138
        & 15 & 10.87\% & 4.26\% & 6.12\%
        & 33 & 23.91\% & 9.38\% & 13.47\% \\
        & AACR & GPT & 42
        & 10 & 23.81\% & 2.84\% & 5.08\%
        & 15 & 35.71\% & 4.26\% & 7.61\% \\
        & & Claude & 214
        & 29 & 13.55\% & 8.24\% & 10.25\%
        & 67 & 31.31\% & 19.03\% & 23.67\% \\
        \cmidrule(lr){2-12}
        & & DeepSeek & 135
        & 38 & 28.15\% & 10.80\% & 15.61\%
        & 56 & 41.48\% & 15.91\% & 23.00\% \\
        & OpenCodeReview & GPT & 197
        & 30 & 15.23\% & 8.52\% & 10.93\%
        & 43 & 21.83\% & 12.22\% & 15.66\% \\
        & & Claude & 373
        & 69 & 18.50\% & 19.60\% & 19.03\%
        & 133 & 35.66\% & 37.78\% & 36.69\% \\
        \cmidrule(lr){2-12}
        & & DeepSeek & 206
        & 66 & 32.04\% & 18.75\% & {23.66\%}
        & 107 & 51.94\% & 30.40\% & {38.35\%} \\
        & \tech{} & GPT & 135
        & 44 & 32.59\% & 12.50\% & {18.07\%}
        & 73 & 54.07\% & 20.74\% & {29.98\%} \\
        & & Claude & 223
        & 87 & 39.01\% & 24.72\% & {30.26\%}
        & 125 & 56.05\% & 35.51\% & {43.48\%} \\
        \midrule
        \multirow{10}{*}{\makecell[l]{\textit{w/o History} (97)}}
        & Codex Review & GPT & 17
        & 5 & 29.41\% & 5.15\% & 8.77\%
        & 8 & 47.06\% & 8.25\% & 14.04\% \\
        \cmidrule(lr){2-12}
        & & DeepSeek & 78
        & 10 & 12.82\% & 10.31\% & 11.43\%
        & 25 & 32.05\% & 25.77\% & 28.57\% \\
        & AACR & GPT & 8
        & 5 & 62.50\% & 5.15\% & 9.52\%
        & 7 & 87.50\% & 7.22\% & 13.33\% \\
        & & Claude & 87
        & 7 & 8.05\% & 7.22\% & 7.61\%
        & 13 & 14.94\% & 13.40\% & 14.13\% \\
        \cmidrule(lr){2-12}
        & & DeepSeek & 41
        & 14 & 34.15\% & 14.43\% & {20.29\%}
        & 22 & 53.66\% & 22.68\% & {31.88\%} \\
        & OpenCodeReview & GPT & 57
        & 9 & 15.79\% & 9.28\% & 11.69\%
        & 12 & 21.05\% & 12.37\% & {15.58\%} \\
        & & Claude & 96
        & 18 & 18.75\% & 18.56\% & 18.65\%
        & 42 & 43.75\% & 43.30\% & {43.52\%} \\
        \cmidrule(lr){2-12}
        & & DeepSeek & 49
        & 12 & 24.49\% & 12.37\% & 16.44\%
        & 18 & 36.73\% & 18.56\% & 24.66\% \\
        & \tech{} & GPT & 36
        & 8 & 22.22\% & 8.25\% & {12.03\%}
        & 8 & 22.22\% & 8.25\% & 12.03\% \\
        & & Claude & 47
        & 14 & 29.79\% & 14.43\% & 19.44\%
        & 24 & 51.06\% & 24.74\% & 33.33\% \\
        \bottomrule
    \end{tabular}}
    \vspace{2pt}
    \parbox{\textwidth}{\scriptsize
    Numbers in parentheses indicate the number of reference
    comments in each repository group.
    }
\end{table}

\smallskip
\noindent
\textbf{The Role of Repository-Specific Review Knowledge.}
To investigate the role of repository-specific review knowledge in \tech{}, we divide the evaluation repositories into two groups according to whether historical PRs are available in the knowledge-source partition of AACR-Bench.
Under our temporal split, these two groups comprise 352 and 97 positive reference comments, respectively.
As shown in Table~\ref{tab:discussion_historical_knowledge}, for repositories with historical PRs, \tech{} consistently outperforms all baselines in both semantic- and line-level F1 across the three LLM backbones.
For repositories without historical PRs, the performance advantages of \tech{} become less substantial.
Nevertheless, \tech{} still achieves higher semantic-level F1 than AACR across all three backbones, while OpenCodeReview exhibits stronger line-level effectiveness.
These results suggest that repository-specific review knowledge may facilitate the identification of issues associated with project-specific practices and recurring review patterns.
Meanwhile, \tech{} does not entirely rely on repository-specific knowledge, as pooled and cross-repository review knowledge, together with repository navigation, can still support issue identification in repositories without local review history.
Although differences in repository characteristics and issue distributions between the two groups may partly account for the observed performance differences, these findings highlight the practical applicability of \tech{} under varying availability of historical review knowledge.
In practice, \tech{} can leverage accumulated review knowledge in established repositories while remaining applicable to repositories without local review history, where repository-specific knowledge could be progressively enriched as new reviews become available.

\smallskip
\noindent
\textbf{Analysis of Non-Instrumental Review Comments.}
To understand \tech{}’s limitations, we manually analyze non-instrumental comments in RQ3 via multi-label coding.
We identify three main causes:
(1) \textit{Reference-alignment gaps and alternative issue discovery} (89.47\%).
\tech{} often identifies plausible concerns absent from or only partially covered by the references.
For example, in HE-175, it detects that the newly read \texttt{manualTests.txt} file is missing from the change, while the references focus on other local issues.
This highlights the limitation of reference-based evaluation and suggests validating unmatched findings against repository evidence.
(2) \textit{Issue-selection and localization drift} (65.79\%).
\tech{} sometimes prioritizes different issues or code regions from human reviewers, as repository-level exploration broadens the candidate space.
This suggests ranking findings by evidence strength, severity, and change proximity.
(3) \textit{Under-modeling of project-specific conventions} (38.82\%).
Some cases involve repository-specific naming, documentation, formatting, testing, or UI conventions.
For instance, in HE-171, the reference expects a project-specific naming convention, whereas \tech{} focuses on an encoding concern.
This suggests incorporating project conventions and historical feedback into review knowledge.
Overall, low-scoring outputs mainly stem from reference gaps, issue prioritization differences, and insufficient modeling of project-specific conventions.
Future work should improve candidate ranking, convention modeling, and evidence-based validation of novel findings.

\smallskip
\noindent
\textbf{Token Consumption Analysis.}
Agentic code review introduces additional inference overhead due to repository exploration and multi-stage reasoning.
To assess the practical efficiency of \tech{}, we distinguish review-time inference costs from one-time review knowledge construction costs.
For review-time inference, following the same consideration as RQ3, we use the GPT-5.6-Terra configurations for all methods.
\tech{} consumes 125.78M tokens, compared with 25.38M for Codex Review, 55.77M for AACR, and 112.73M for OpenCodeReview.
Although \tech{} incurs the highest token usage, it requires only 11.6\% more tokens than OpenCodeReview, while achieving substantially better review effectiveness.
The additional consumption is associated with task-oriented repository navigation and knowledge-guided multi-stage reasoning, which require additional repository evidence and intermediate reasoning.
For review knowledge construction, the main knowledge operationalization pipeline consumes approximately 125.5M tokens, corresponding to an average end-to-end construction cost of approximately 52.1K tokens per ReviewProcedure.
Unlike review-time inference, the constructed review knowledge can be persistently stored and reused across subsequent review tasks without repeated construction.
Consequently, the initial construction cost can be amortized over an increasing number of review tasks, reducing its relative contribution to the overall cost in long-term deployment.
Overall, \tech{} introduces additional knowledge construction costs and moderate review-time inference overhead in exchange for improved review effectiveness, while persistent knowledge reuse makes its construction cost more manageable in practical applications.

\section{Threats to Validity}
\label{sec:threat}

\textbf{Internal Validity}.~
A potential threat is data leakage, as studied LLMs may have encountered benchmark repositories during pre-training, a concern reported in prior LLM-based software engineering studies~\cite{DBLP:conf/icse/GengWD00JML24,DBLP:conf/icse/NashidSM23}.
Although proprietary training data cannot be inspected, we reduce this risk by isolating evaluation artifacts, chronologically splitting AACR-Bench at PR boundaries, and removing overlapping repositories from ContextCRBench.
Moreover, AACR and \tech{} use the same LLM backbone and repository snapshot, while \tech{} achieves better performance, suggesting that improvements mainly come from the proposed repository-navigation and review-knowledge mechanisms.
Nevertheless, pre-training exposure cannot be completely excluded.

\smallskip
\noindent
\textbf{External Validity}.~
Our evaluation is based on open-source repositories from AACR-Bench and ContextCRBench, which may not fully represent proprietary systems, organization-specific review practices, or repositories with limited historical reviews.
The imbalance among issue categories may also affect aggregate results.
We mitigate this concern by reporting category-wise performance and evaluating three LLMs from different providers.
However, the findings may not directly generalize to future models, alternative agent frameworks, or industrial review environments.

\smallskip
\noindent
\textbf{Construct Validity}.~
Benchmark reference comments may not exhaust all valid review concerns, and line-level matches do not necessarily imply semantic equivalence.
We mitigate this threat by reporting both line- and semantic-level metrics, evaluating negative examples, and complementing automatic evaluation with human assessment.
Human judgments may also introduce subjectivity.
To mitigate this threat, we recruit two experienced developers who are independent of the authors of this paper, adopt predefined evaluation criteria, and measure inter-rater agreement.


\section{Conclusion}
\label{sec:conclusion}

In this paper, we propose \tech{}, a repository-aware and review-knowledge-augmented agentic framework for repository-level code review.
\tech{} combines repository navigation, progressive review knowledge operationalization, and knowledge-guided review execution to support evidence-grounded review decisions.
Across three LLM backbones, \tech{} consistently outperforms agentic baselines, improving semantic- and line-level F1 by 44.2\% and 39.3\% on average, respectively.
Ablation, human, and fidelity analyses further demonstrate the effectiveness of the proposed design and the reliability of the constructed review knowledge.
Future work can improve evidence-aligned knowledge abstraction, support continual knowledge adaptation, and further evaluate \tech{} in industrial code review settings.

\begin{acks}

This work was supported by the National Natural Science Foundation of China under Grant Nos. 62472310, 62322208, 62232001. 

\end{acks}

\bibliographystyle{ACM-Reference-Format}
\bibliography{sample-base}










\end{document}